\documentclass[conference]{IEEEtran}
\IEEEoverridecommandlockouts
\usepackage{cite}
\usepackage{amsmath,amssymb,amsfonts}
\usepackage{algorithmic}
\usepackage{graphicx}
\usepackage{textcomp}
\usepackage{changepage}
\usepackage{xcolor}
\usepackage{array}
\usepackage{booktabs} 
\usepackage{newtxtext} 
\usepackage{color}
\usepackage{hyperref}
\usepackage{url}
\usepackage{tabularx}
\usepackage[table]{xcolor} 
\usepackage{float}
\usepackage{multirow}

\usepackage{longtable}
\usepackage{graphicx} 
\usepackage{lscape} 
\usepackage{lscape} 

\newcommand{\best}[1]{\cellcolor{lightblue}\textbf{#1}}

\usepackage{listings}
\usepackage{cleveref}
\usepackage{mathrsfs} 
\usepackage{graphicx} 
\usepackage{subcaption} 
\usepackage{makecell}
\usepackage{booktabs}
\usepackage{pifont}
\usepackage{adjustbox}  
\usepackage{booktabs} 
\renewcommand{\arraystretch}{1.2}
\def\BibTeX{{\rm B\kern-.05em{\sc i\kern-.025em b}\kern-.08em
    T\kern-.1667em\lower.7ex\hbox{E}\kern-.125emX}}

\begin{document}

\title{HierAssert: Bridging Specifications and RTL Implementations through Hierarchical Constraint Construction for RTL Assertion Generation}

\author{
\IEEEauthorblockN{Yonghao Wang\textsuperscript{1},
Sing Sen Ye\textsuperscript{1},
Long Fung LOK\textsuperscript{1},
Hongqin Lyu\textsuperscript{2},
and
Evangeline F.Y. Young\textsuperscript{1}
}
\IEEEauthorblockA{\textsuperscript{1}The Chinese University of Hong Kong; 
\\
State Key Lab of Processors, Institute of Computing Technology, CAS
}
}


\maketitle

\begin{abstract}
Assertion generation is essential for register-transfer level (RTL) functional verification. Despite the promise of large language models (LLMs), generating reliable, sufficiently restrictive, and complete assertions for error detection remains challenging. Existing methods combine specification-driven property extraction with RTL-aware constraint construction, yet face difficulties translating high-level specifications into precise RTL behaviors, while excessive reliance on implementation details may introduce behaviors insufficiently grounded in the specifications. To address these challenges, we propose HierAssert, a hierarchical constraint construction framework for LLM-assisted RTL assertion generation. It decomposes architectural requirements into functional responsibilities and fine-grained behavioral constraints through specification-grounded decomposition and implementation-aware construction. Moreover, SAT-based contract composition and counterexample-guided refinement identify constraint gaps and guide targeted refinement, ensuring collective consistency with architectural requirements. Experiments on six module- and CPU-level RTL benchmarks show that HierAssert achieves average syntax pass, proven, COI coverage, proof-core coverage, and mutation-based error detection rates of 99.99\%, 94.46\%, 89.75\%, 84.01\%, and 34.71\%, respectively. It substantially outperforms three existing methods across all five metrics, demonstrating its effectiveness in generating reliable, sufficiently restrictive assertions for detecting subtle RTL defects. The full implementation is available in the repository\footnote{\url{https://github.com/Wangsafa/HierAssert.git}}.
\end{abstract}

\section{Introduction}

Functional verification ensures that Register-Transfer Level (RTL) implementations comply with architectural specifications. Assertion-based verification (ABV) is widely adopted for its improved observability and ability to reduce simulation debugging time by up to 50\% \cite{b1}. However, growing RTL design complexity makes manual assertion writing increasingly burdensome, making the development of efficient assertion generation methods an urgent necessity.

Early automated approaches rely on predefined templates \cite{b3} or extract behavioral properties from simulation waveforms and execution traces, as in HARM \cite{b4} and GoldMine \cite{b5}. However, fixed patterns limit their ability to capture complex RTL semantics. Recent advances in large language models (LLMs) offer new opportunities. By jointly interpreting specifications and RTL code \cite{b7, b6, b9, b10}, LLMs can generate assertions better aligned with functional requirements and implementation contexts, narrowing the semantic gap of earlier approaches \cite{b8}.

\begin{figure}[t]
    \centering
    \includegraphics[width=1\linewidth]{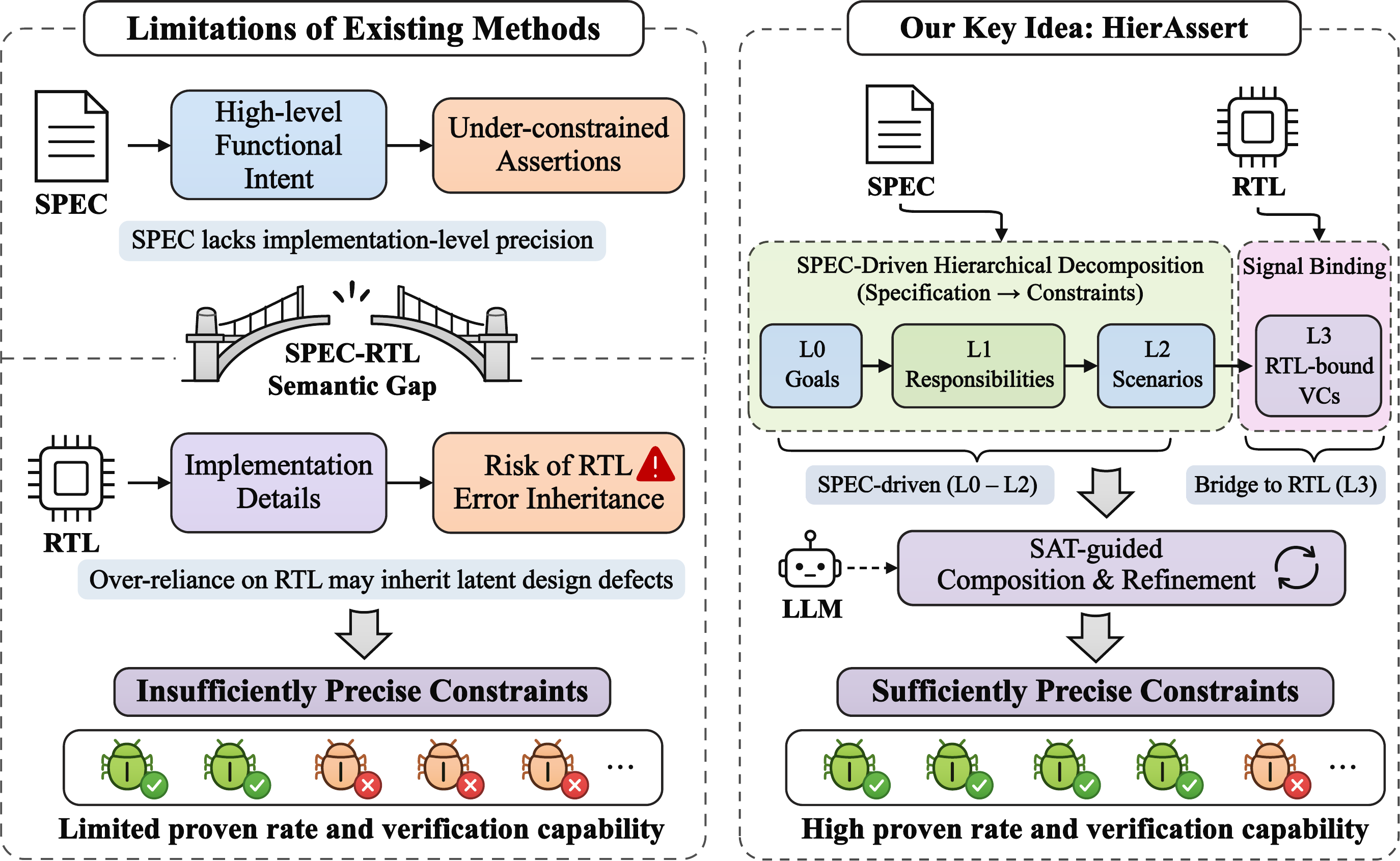}
    \caption{Motivation and overview of HierAssert.}
    \label{fig:intro}
\end{figure}

Despite advances in LLM-based assertion generation, existing methods still face two major challenges. First, assertion reliability is insufficient, particularly for large-scale and complex RTL designs, where syntax validity and formal provability may decline substantially. Even proven rates of 70--80\% leave many assertions unusable for automated verification. More importantly, mutation-based error detection remains challenging for both foundation LLMs and existing generation methods. At the model level, AssertLLM2 \cite{b13} reports that none of the evaluated state-of-the-art LLMs achieves an error detection rate (EDR) above 12\% on its public dataset. At the method level, existing LLM-based approaches also exhibit limited mutation detection performance \cite{b6,b8,b15,b16, b20}, despite employing various strategies. However, detecting design defects is the primary objective of assertion-based verification.

One major reason for these limitations is the lack of fine-grained guidance for constraint construction. Although existing methods explore various strategies to identify verification targets and extract functional properties, identifying what needs to verify does not ensure that LLMs can translate these intentions into correct and complete assertions. Another reason lies in the inherent gap between high-level specifications and low-level RTL implementations. Specification-only constraint derivation is difficult because specifications describe high-level requirements without fully capturing implementation details. Conversely, excessive reliance on RTL may cause generated assertions to inherit existing design defects, preventing them from exposing the very errors they are intended to detect \cite{b11}.

These challenges highlight the need for a generation strategy that bridges specification-level functional requirements and RTL-level implementation behaviors. Assertions must be implementation-aware enough to constrain critical design behaviors while remaining grounded in intended functionality rather than merely reproducing existing RTL logic. Furthermore, varying behavioral complexities across RTL components require appropriately precise and restrictive constraints to capture their functionality. Such constraints are essential for generating reliable assertions and improving error detection capability, as shown in Fig.~\ref{fig:intro}.

To address these challenges, we introduce HierAssert, a hierarchical constraint construction framework for LLM-assisted RTL assertion generation. It decomposes architectural requirements into functional responsibilities and fine-grained behavioral constraints through SPEC-grounded decomposition and implementation-aware construction. SAT-based contract composition and counterexample-guided refinement further identify constraint gaps and improve collective completeness. By integrating these strategies, HierAssert aims to generate reliable and sufficiently restrictive assertions, thereby improving the reliability and efficiency of automated verification.

The contributions of this paper are summarized as follows:
\begin{enumerate}[]
    \item We propose a specification-grounded hierarchical constraint construction strategy that bridges high-level specifications and RTL implementations, guiding the generation of reliable and sufficiently restrictive assertions while mitigating the risk of inheriting latent errors from the RTL under verification.
    \item We introduce an anchor-based SAT mechanism to assess whether child assertions collectively satisfy their corresponding architectural requirements. SAT counterexamples expose missing constraints and guide targeted SPEC-grounded refinement, improving the completeness of generated assertion suites.
    \item We develop HierAssert, an LLM-assisted framework integrating SPEC-grounded hierarchical decomposition, implementation-aware constraint construction, and SAT-based contract refinement to improve assertion reliability and completeness, thereby advancing automated RTL verification.
    \item We evaluate HierAssert on six module-level and CPU-level RTL benchmarks against three existing assertion generation methods. HierAssert achieves an average syntax pass rate of 99.99\%, proven rate of 94.46\%, COI coverage of 89.75\%, proof-core coverage of 84.01\%, and mutation-based error detection rate of 34.71\%, demonstrating significantly improved assertion reliability, structural coverage, and error detection effectiveness.
\end{enumerate}

\section{Background and Related Work}

\subsection{Traditional Assertion Generation}

Early assertion generation methods mainly rely on predefined templates, static analysis, or simulation traces. Hekmatpour and Salehi propose a schema-driven approach that constructs assertions using predefined templates \cite{b3}. GoldMine combines data mining with static analysis to extract candidate properties from RTL designs \cite{b5}, while HARM incorporates user-provided hints and temporal logic templates to guide trace-based property mining \cite{b4}. Although these approaches provide effective mechanisms for property discovery, their capabilities are constrained by predefined patterns or observed execution behaviors, making it difficult to capture complex functional requirements comprehensively.

\subsection{SPEC-Driven Assertion Generation}

Recent studies have explored generating assertions directly from natural-language design specifications. AssertLLM introduces a multi-LLM framework to extract structured information from design specifications and generate corresponding assertions \cite{b6}. Spec2Assertion employs chain-of-thought reasoning and progressive regularization to generate pre-RTL assertions directly from design specifications \cite{b17}. AssertCoder further explores multimodal specification-driven generation, extracting structured semantic information from textual descriptions, tables, diagrams, and formulas to guide SVA synthesis \cite{b18}. These methods leverage the semantic understanding capabilities of LLMs to capture design intent. However, specifications generally describe high-level functional requirements and may lack the implementation details needed to construct sufficiently restrictive assertions for detecting subtle RTL defects.

\subsection{Joint SPEC and RTL-Based Assertion Generation}

To bridge the gap between functional specifications and implementation details, recent approaches incorporate both SPEC and RTL information into assertion generation. AssertionForge constructs structured representations of specifications and RTL to facilitate context-aware assertion generation \cite{b15}. AssertGen establishes cross-layer signal connections to associate specification-level requirements with implementation signals \cite{b8}. DeepAssert further employs static analysis to guide module-level specification extraction and fine-grained assertion mining \cite{b11}. Despite these advances, effectively balancing specification-level functional intent and implementation-level constraints remains challenging. Excessive reliance on RTL implementation details may cause generated assertions to inherit existing design defects, whereas insufficient implementation awareness can result in overly loose properties with limited error detection capability.

\section{HierAssert Framework}

\begin{figure*}[t]
    \centering
    \includegraphics[width=1\linewidth]{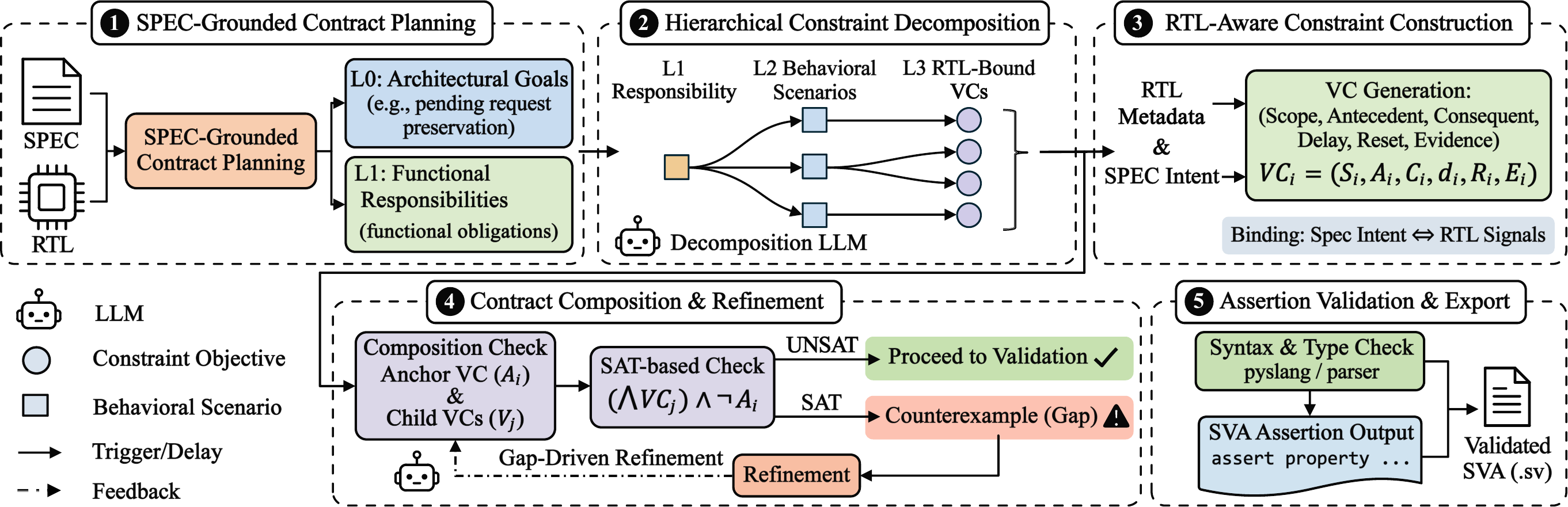}
    \caption{Overall framework of HierAssert.}
    \label{fig:framework}
\end{figure*}

\subsection{Framework Overview}

HierAssert is a hierarchical assertion generation framework that progressively transforms system-level functional requirements into fine-grained, RTL-grounded verification conditions. Unlike approaches that directly generate assertions from complete specifications or isolated RTL modules, HierAssert organizes verification objectives into four levels, ranging from architectural goals to individual RTL case branches. As illustrated in Fig.~\ref{fig:framework}, given a design specification (SPEC) and its corresponding RTL implementation, HierAssert first extracts functional requirements and analyzes the RTL structure. It then constructs a hierarchical contract representation, progressively decomposes architectural goals into independently verifiable behavioral scenarios, and binds the resulting leaf-level behaviors to concrete RTL signals and temporal conditions. Finally, a contract composition mechanism checks whether the generated assertions collectively preserve the intended architectural requirements. The framework consists of five main stages: (1) SPEC-grounded contract planning, (2) hierarchical constraint decomposition, (3) RTL-aware constraint construction, (4) contract composition and refinement, and (5) assertion validation and export.

\subsection{SPEC-Grounded Contract Planning}

The first stage establishes the functional foundation of assertion generation. HierAssert initially identifies the architectural behaviors that must be verified from the design specification. Before generation, the SPEC is converted into page-indexed text blocks to preserve evidence references. Meanwhile, the RTL is parsed and elaborated to extract module hierarchies, signal declarations, parameters, clock and reset configurations, and source-code regions. Each region is further characterized by its read/write dependencies, branching complexity, register information, and mutation sites. These structural features provide implementation context for subsequent constraint decomposition and generation.

A verification-priority extraction process first identifies important functional requirements, together with their corresponding module scopes, observable signals, and supporting specification evidence. Each extracted priority contains a specification page reference and a corresponding textual quotation. These references are validated against the original specification to prevent unsupported requirements from entering the generation process.

Based on these requirements, HierAssert organizes the design objectives into two initial abstraction levels:

\begin{itemize}
    \item \textbf{L0 -- Architectural Goals:} High-level functional objectives derived from the SPEC, describing the overall behaviors that the design must guarantee.
    \item \textbf{L1 -- Functional Responsibilities:} Individual responsibilities associated with specific RTL modules or cross-module interactions. Each responsibility identifies the behavior to be verified, its corresponding module scope, and relevant RTL regions.
\end{itemize}

Each L0 goal is associated with multiple L1 responsibilities. For example, data correctness, transaction sequencing, and information transfer between interfaces are treated as separate verification responsibilities rather than being combined into a single broad requirement. Throughout this process, the SPEC remains the authoritative source of functional intent, while RTL information is primarily used to identify implementation boundaries, signal mappings, temporal relationships, and actual control priorities. This separation reduces the risk of deriving expected behavior merely by reproducing the existing implementation.

\begin{figure}[t]
    \centering
    \includegraphics[width=1\columnwidth]{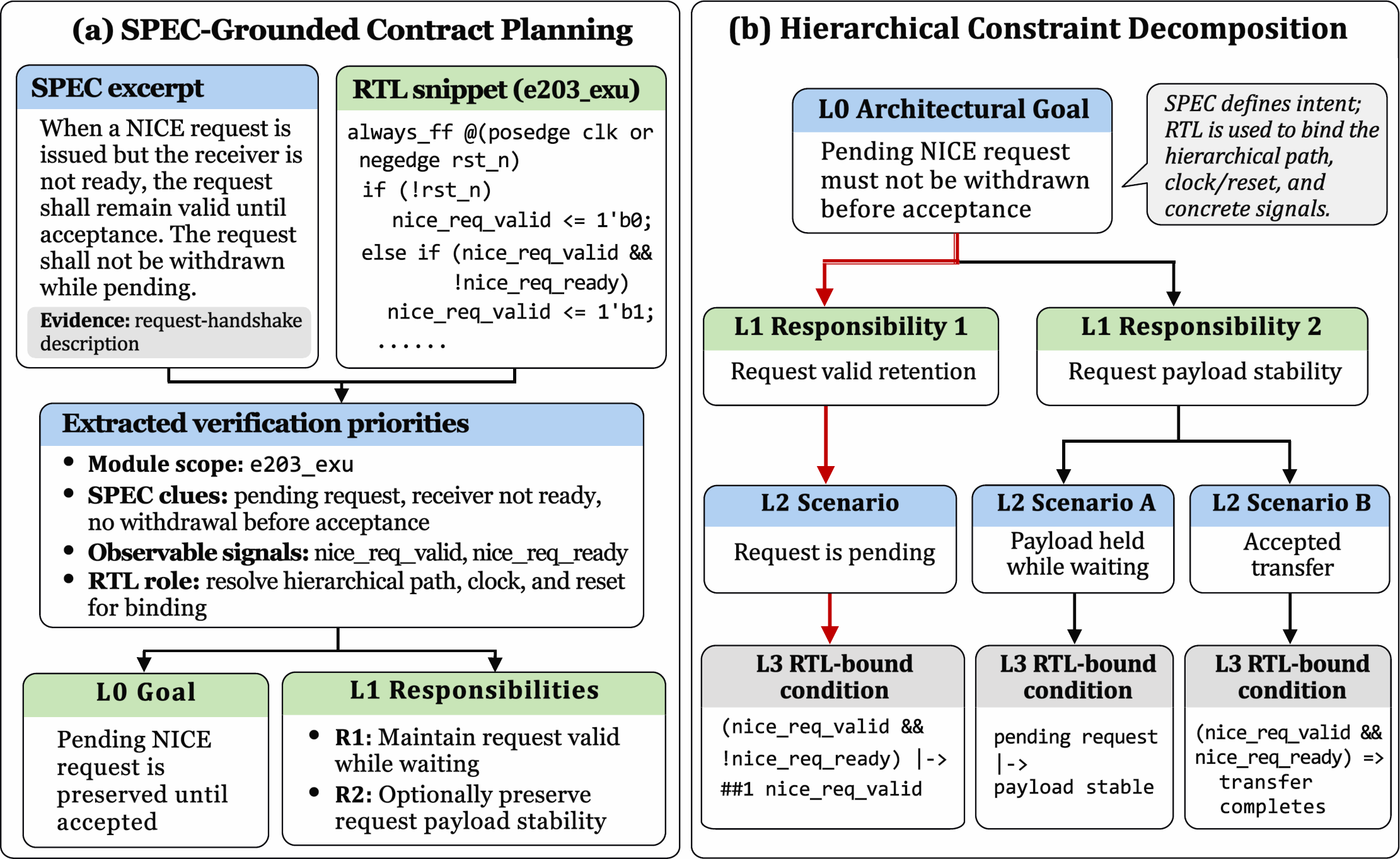}
    \caption{Example of SPEC-grounded hierarchical decomposition and constraint construction on the E203 benchmark.}
    \label{fig:hier}
\end{figure}

\subsection{Hierarchical Constraint Decomposition}

After establishing the initial architectural goals and functional responsibilities, HierAssert progressively decomposes them into finer-grained behavioral constraints. The objective is to transform broad functional requirements into sufficiently specific verification scenarios without unnecessarily reproducing implementation details.

Building upon the architectural goals and functional responsibilities established in the previous stage, HierAssert further decomposes the verification targets into two finer-grained levels:

\begin{itemize}
    \item \textbf{L2 -- Behavioral Scenarios:} Independently verifiable cases obtained by decomposing each functional responsibility.
    \item \textbf{L3 -- RTL-Bound Verification Conditions:} Concrete verification conditions that specify the triggering signals, expected outcomes, and temporal relationships for each leaf-level scenario.
\end{itemize}

The decomposition starts from the L1 responsibilities. For each responsibility, the LLM analyzes its functional meaning, relevant specification evidence, module structure, and actual RTL control priorities to identify distinct behavioral scenarios. Rather than simply rewriting the parent requirement, each child scenario must specify an explicit triggering condition and its corresponding observable behavior. Depending on the requirement, the decomposition considers different behavioral dimensions, including normal operation, hold and negative conditions, boundary cases, priority and concurrent events, and data integrity. For multi-module interactions, behavioral handoffs are expressed through observable interface signals rather than reproducing internal implementation paths. A simple example extracted from e203 is shown in Fig.~\ref{fig:hier} (a).

Importantly, HierAssert does not enforce the same decomposition depth for every responsibility. If a requirement already represents an independently verifiable behavior, it can directly become a leaf node. RTL regions associated with important functional signals receive greater attention during verification decomposition. In particular, module input/output ports and sequential registers are considered important verification targets, as they carry inter-module information and reflect temporal state transitions. Functional operations involving these signals are therefore given higher priority for fine-grained analysis and verification. This allows HierAssert to allocate different levels of attention to different RTL regions, rather than applying a uniform decomposition granularity across the entire design.

Each L2 operation is associated with its corresponding L0 goal and L1 responsibility, while its L3 subregions inherit the same functional context. This establishes a traceable mapping from specification-level requirements to implementation-level operations and their individual conditional behaviors, providing the structural foundation for subsequent verification condition generation.

\subsection{RTL-Aware Constraint Construction}

Once the behavioral hierarchy has been established, HierAssert transforms its leaf-level scenarios into concrete verification conditions (VCs). This stage bridges specification-grounded functional requirements and the actual signals and temporal behaviors of the RTL implementation.

For each leaf behavior, the generation process constructs one or more VCs, each describing an independently verifiable functional relationship. A VC contains the following elements:

\begin{itemize}
    \item \textbf{Scope:} The RTL module in which the property is evaluated.
    \item \textbf{Antecedent:} The triggering condition under which the specified behavior must hold.
    \item \textbf{Consequent:} The expected observable result or state transition.
    \item \textbf{Delay:} The number of clock cycles between the triggering condition and the expected result.
    \item \textbf{Reset Mode:} Whether normal assertion checking is disabled during reset or reset behavior is explicitly observed.
    \item \textbf{Evidence and Region:} The supporting SPEC reference and corresponding RTL source regions.
\end{itemize}

Formally, a verification condition is represented as:
\[
VC_i=(S_i,A_i,C_i,d_i,R_i,E_i),
\]
where $S_i$ denotes the module scope, $A_i$ and $C_i$ represent the antecedent and consequent, respectively, $d_i$ specifies the temporal delay, $R_i$ defines the reset mode, and $E_i$ records the supporting specification evidence and RTL source regions.

The temporal relationship between the antecedent and consequent is explicitly captured by $d_i$. Specifically, when $A_i$ holds at cycle $t$, the corresponding consequent $C_i$ is required to hold at cycle $t+d_i$. This relationship is formally expressed as:
\[
A_i(t)\Rightarrow C_i(t+d_i).
\]

A central design principle of HierAssert is to separate functional constraint derivation from RTL signal binding. The SPEC serves as the authoritative source for defining the triggering conditions, expected outcomes, and temporal requirements, whereas RTL information is primarily used to resolve signal mappings, module scopes, and clock/reset configurations. Specifically, the antecedent and consequent must express a functional relationship established by the specification rather than merely reproduce an existing RTL assignment. A simple example is illustrated in Fig.~\ref{fig:hier}(b).

RTL analysis also helps identify candidate reset, load, arbitration, and write-control conditions that may affect the specified behavior. However, these implementation details are not independently treated as sources of functional correctness. For example, when constructing a register-update property, the expected value and applicable control priority must be justified by the SPEC. RTL control conditions are used to identify the corresponding signal relationships and determine how the specified behavior can be observed. If a priority relationship cannot be established from the specification, it is not directly adopted as an expected functional constraint. Similarly, hold properties are generated only when the corresponding state-preservation requirement is supported by the SPEC.

This separation is particularly important for avoiding error inheritance from the design under verification. HierAssert discourages assertions that simply reproduce internal FSM encodings, individual RTL branches, or bit-level assignments as expected behavior. Consequently, RTL implementation details provide the means to instantiate and observe functional constraints without determining their expected outcomes.

For module-boundary contracts, the consequent is further required to constrain a relevant observable output or state effect identified by the functional hierarchy. Internal implementation signals may serve as intermediate conditions when necessary, but they cannot replace the functional guarantees established by the SPEC. Cross-module interactions are consequently expressed through explicitly mapped interface signals, preserving the connection between architectural requirements and observable design behavior.

Finally, all generated VCs undergo validation against the elaborated RTL. Each candidate must retain its supporting specification evidence and correspond to valid RTL signals and regions. Candidates containing unsupported signal references or invalid expressions are rejected before proceeding to contract composition.

\subsection{SAT-Based Contract Composition and Refinement}

\begin{figure}[t]
    \centering
    \includegraphics[width=1\columnwidth]{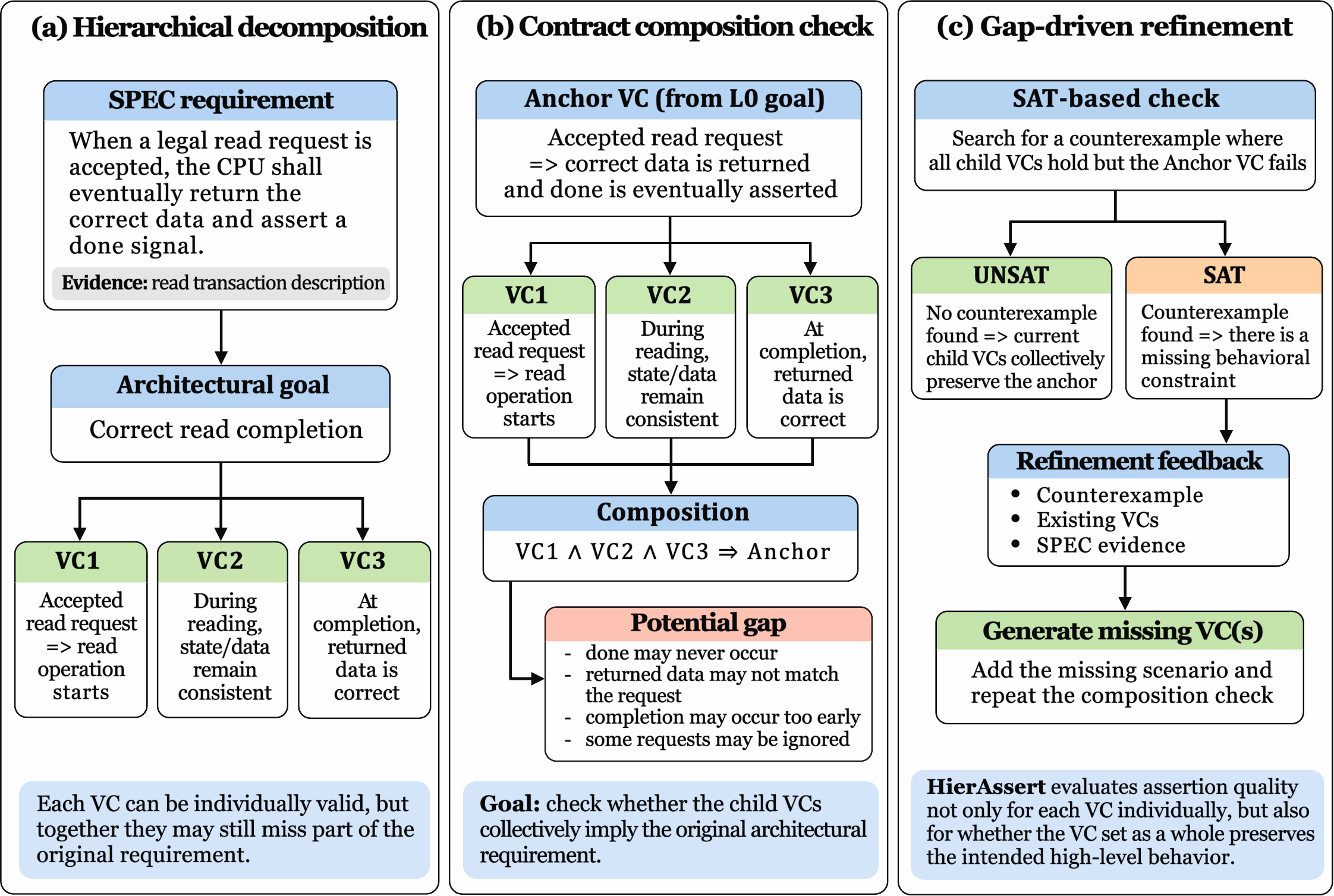}
    \caption{Example of contract combination and gap-driven refinement.}
    \label{fig:gap-driven}
\end{figure}

Although hierarchical decomposition produces fine-grained VCs, individually valid assertions do not necessarily guarantee that their combination adequately captures the original architectural requirements. To address this issue, HierAssert introduces a contract composition mechanism to evaluate whether the generated child VCs collectively preserve their corresponding high-level functional requirements.

For each L0 architectural goal, HierAssert independently generates a specification-based anchor VC, which captures the core functional requirement and serves as a reference for evaluating its associated child VCs. Let $\mathcal{V}_i$ denote the set of child VCs associated with architectural goal $G_i$, and let $A_i$ denote its corresponding anchor. The desired relationship is:

\[
\bigwedge_{VC_j\in\mathcal{V}_i}VC_j
\Rightarrow A_i
\]

This relationship requires that whenever all child VCs hold, their corresponding architectural requirement must also be satisfied.

To verify this relationship, HierAssert constructs an abstract verification model containing the anchor and its associated child VCs, preserving the explicit signal connections between relevant RTL modules while treating unconstrained signal histories as free inputs. The implication is then checked using a bounded SAT-based analysis by examining:

\[
\left(\bigwedge_{VC_j\in\mathcal{V}_i}VC_j\right)
\land \neg A_i
\]

If the formula is satisfiable (SAT), the solver identifies a counterexample in which all child VCs hold but the anchor is violated, revealing a potential gap in the generated constraints. If it is unsatisfiable (UNSAT), no such counterexample exists within the constructed model and checking bounds, indicating that the child VCs collectively imply the anchor. 

When a gap is identified, the corresponding counterexample, existing child VCs, and specification evidence are returned to the LLM for targeted refinement. The LLM is instructed to identify and supplement missing specification-supported behavioral constraints rather than simply reproducing the anchor as a child assertion. Newly generated VCs are subsequently validated and incorporated into the composition model for another round of checking. An example is shown in Fig.~\ref{fig:gap-driven}.

Through this process, HierAssert evaluates assertion quality at both the individual and collective levels. Rather than relying solely on the validity of individual properties, contract composition further examines whether their combined constraints preserve the intended high-level functional requirements.

\subsection{Assertion Validation and Export}

HierAssert validates each VC before export. It first checks the antecedent and consequent for expression syntax, and valid signal references. HierAssert uses the open-source Slang front end through its Python bindings, \texttt{pyslang}, to parse and elaborate the assertion prototype together with the original RTL. This step verifies that hierarchical references resolve in the intended scope and that the expressions are type-correct. Finally, the validated assertions are exported as SystemVerilog properties with the corresponding clock and reset conditions. An example assertion generated from Responsibility 1 in Fig.\ref{fig:hier} (b) is shown below:

\begin{lstlisting}
assert property (@(posedge e203_exu.clk)disable iff (!e203_exu.rst_n)
  (nice_req_valid && !nice_req_ready)|-> ##1 (nice_req_valid == 1'b1
));
\end{lstlisting}

In summary, HierAssert establishes a systematic transformation from specification-level architectural goals to hierarchical behavioral constraints and finally to executable RTL-bound assertions. By combining specification-grounded planning, adaptive hierarchical decomposition, implementation-aware constraint construction, and contract-level composition checking, the framework aims to generate assertions that capture functional intent while providing sufficiently restrictive conditions for detecting RTL defects.

\section{Experiments}

\subsection{Benchmarks and Experimental Setup}

To evaluate HierAssert across different design scales and abstraction levels, we select six benchmark designs covering both block-level and CPU-level verification. The block-level benchmarks include I2C, SHA3, and Pairing \cite{b6}, representing individual hardware modules with varying functional complexity. The CPU-level benchmarks include PicoRV32 \cite{b21}, TinyRISCV \cite{b22}, and E203 \cite{b23}, which are complete processor designs with more complex architectural behaviors and inter-module dependencies. Table~\ref{tab:benchmarks} summarizes the characteristics of these designs, where LoC denotes the number of lines of RTL code and Num. of Cells denotes the number of synthesized cells.

\begin{table}[t]
\centering
\renewcommand{\arraystretch}{1.2}
\caption{Summary of benchmark designs.}
\label{tab:benchmarks}
\setlength{\tabcolsep}{4pt}
\begin{tabular}{c|c|c|c}
\hline
\hline
\textbf{Design Level} &
\textbf{Name} &
\textbf{LoC} &
\textbf{Num. of Cells} \\
\hline
\multirow{3}{*}{Block-Level}
& \texttt{I2C} & 5,369 & 756 \\
& \texttt{SHA3} & 141,185 & 22,228 \\
& \texttt{Pairing} & 1,561,498 & 228,287 \\
\hline
\multirow{3}{*}{CPU-Level}
& \texttt{PicoRV32} & 19,651 & 9,587 \\
& \texttt{TinyRISCV} & 2,435,083 & 582,488 \\
& \texttt{E203} & 33,644,956 & 3,323,820 \\
\hline
\hline
\end{tabular}
\end{table}

All experiments are conducted on a server equipped with four Intel Xeon E7-4820 v3 CPUs running at 1.90 GHz. Formal verification is performed using Cadence JasperGold (version 2025.12p002) \cite{b24}. To evaluate the effectiveness of HierAssert, we compare it with three existing LLM-based assertion generation methods, namely Spec2Assertion (SA)\cite{b17}, AssertMiner-pro (AM-Pro) \cite{b19}, and AssertionForge
(AF) \cite{b15}. For a fair comparison, all methods adopt DeepSeek-V4.1 Flash as the underlying model and are evaluated on the same benchmark designs using the same formal verification environment.

\subsection{Evaluation Metrics}

We adopt a set of evaluation metrics to assess the generated assertions from multiple perspectives, including assertion quantity, structural coverage, formal verification effectiveness, and fault detection capability. The metrics are collected using Cadence JasperGold, as summarized in Table~\ref{tab:metrics}.

\begin{table}[t]
\centering
\renewcommand{\arraystretch}{1.2}
\caption{Summary of evaluation metrics.}
\label{tab:metrics}
\setlength{\tabcolsep}{4pt}
\begin{tabular}{c|p{5.75cm}}
\hline
\hline
\multicolumn{1}{c|}{\textbf{Metrics}} &
\multicolumn{1}{c}{\textbf{Description}} \\
\hline
$N$   & Number of generated assertions. \\
$SR$  & Rate of syntax-correct SVAs. \\
$PR$  & Rate of proven SVAs among generated SVAs. \\
$COI$ & Design logic potentially influencing a property. \\
$PC$  & Design logic required to prove a property. \\
$ER$  & Error detection rate in mutation testing. \\
\hline
\hline
\end{tabular}
\end{table}

These metrics evaluate assertion generation from three perspectives. $N$, $SR$, and $PR$ assess generation capability and assertion validity; $COI$ and $PC$ evaluate the structural coverage and proof relevance of the generated assertions; and $ER$ measures the effectiveness of the generated assertions in detecting injected faults through mutation testing.

\subsection{Evaluation of Assertion Generation Reliability}

Table~\ref{tab:generation_quality} compares assertion generation quantity, syntax pass rate, and proven rate across six benchmarks. HierAssert generates an average of 972.5 assertions per design. Since assertion quantity alone does not indicate verification quality, we further evaluate their validity and formal verification effectiveness.

HierAssert achieves an average syntax pass rate of 99.99\%, substantially outperforming all three baselines and maintaining nearly perfect results across all six designs. Such high syntax validity minimizes compilation failures when invoking formal verification tools, reducing interruptions and manual intervention in automated verification workflows. More importantly, HierAssert achieves the highest average proven rate of 94.46\%, compared with 63.88\% for AM-Pro, 48.32\% for SA, and 42.47\% for AF, while consistently leading across all six benchmarks. The high proven rate further improves the reliability of automated verification by ensuring that a greater proportion of generated assertions can be successfully established through formal proof.

These results demonstrate that, unlike existing methods where increasing assertion generation often comes at the cost of a lower proven rate, HierAssert maintains a high proven rate across all benchmarks. This highlights the effectiveness of its hierarchical constraint construction, which provides more systematic and fine-grained guidance for generating verifiable assertions.

\definecolor{lightblue}{RGB}{220,235,247}

\begin{table*}[t]
\centering
\scriptsize
\caption{Evaluation of assertion generation and formal verification quality.}
\label{tab:generation_quality}
\setlength{\tabcolsep}{4pt}
\renewcommand{\arraystretch}{1.15}

\resizebox{0.85\textwidth}{!}{
\begin{tabular}{lcccccccccccc}
\toprule
\multirow{2}{*}{\textbf{Design}} &
\multicolumn{4}{c}{\textbf{$N$}} &
\multicolumn{4}{c}{\textbf{$SR$ (\%)}} &
\multicolumn{4}{c}{\textbf{$PR$ (\%)}} \\
\cmidrule(lr){2-5}
\cmidrule(lr){6-9}
\cmidrule(lr){10-13}
& \textbf{Ours} & SA & AM-Pro & AF
& \textbf{Ours} & SA & AM-Pro & AF
& \textbf{Ours} & SA & AM-Pro & AF \\
\midrule
I2C
& 173 & 84 & 167 & 845
& \best{100.00} & 71.43 & 99.40 & 86.15
& \best{91.33} & 58.93 & 73.65 & 38.75 \\

SHA3
& 269 & 35 & 103 & 354
& \best{100.00} & 97.14 & 99.03 & 87.29
& \best{89.59} & 67.65 & 66.99 & 70.34 \\

Pairing
& 1421 & 67 & 808 & 258
& \best{99.93} & 64.18 & 88.24 & 71.71
& \best{90.85} & 31.34 & 59.65 & 48.45 \\

TinyRISCV
& 493 & 77 & 171 & 628
& \best{100.00} & 50.65 & 77.78 & 87.72
& \best{97.00} & 33.77 & 74.27 & 34.43 \\

PicoRV32
& 304 & 88 & 56 & 1369
& \best{100.00} & 73.86 & 94.64 & 43.17
& \best{100.00} & 54.55 & 51.79 & 28.12 \\

E203
& 3175 & 119 & 1686 & 4857
& \best{100.00} & 66.39 & 78.77 & 75.99
& \best{97.98} & 43.70 & 56.94 & 34.73 \\
\midrule
\textbf{Avg.}
& 972.50 & 78.33 & 498.50 & 1385.17
& \best{99.99} & 70.61 & 89.64 & 75.34
& \best{94.46} & 48.32 & 63.88 & 42.47 \\
\bottomrule
\end{tabular}
}
\end{table*}

\begin{table*}[t]
\centering
\scriptsize
\caption{Evaluation of structural coverage and proof relevance.}
\label{tab:structural_coverage}
\setlength{\tabcolsep}{7pt}
\renewcommand{\arraystretch}{1.15}

\resizebox{0.69\textwidth}{!}{
\begin{tabular}{lcccccccc}
\toprule
\multirow{2}{*}{\textbf{Design}} &
\multicolumn{4}{c}{\textbf{$COI$ (\%)}} &
\multicolumn{4}{c}{\textbf{$PC$ (\%)}} \\
\cmidrule(lr){2-5}
\cmidrule(lr){6-9}
& \best{Ours} & SA & AM-Pro & AF
& \best{Ours} & SA & AM-Pro & AF \\
\midrule
I2C
& \best{98.69} & 90.65 & 92.80 & 91.04
& \best{99.21} & 20.55 & 80.76 & 75.95 \\

SHA3
& \best{88.27} & 85.90 & 85.90 & 85.90
& 88.07 & 57.37 & \best{91.78} & 83.46 \\

Pairing
& \best{89.22} & 34.56 & 83.96 & 87.64
& \best{84.96} & 26.45 & 75.96 & 62.54 \\

TinyRISCV
& \best{91.53} & 15.85 & 91.49 & 86.45
& \best{91.81} & 6.45 & 86.10 & 62.43 \\

PicoRV32
& \best{79.11} & 44.71 & 50.00 & 48.02
& \best{48.88} & 4.48 & 3.82 & 10.87 \\

E203
& \best{91.70} & 68.89 & 80.04 & 69.57
& \best{91.12} & 63.43 & 71.65 & 67.76 \\
\midrule
\textbf{Avg.}
& \best{89.75} & 56.76 & 80.70 & 78.10
& \best{84.01} & 29.79 & 68.35 & 60.50 \\
\bottomrule
\end{tabular}
}
\end{table*}

\subsection{Evaluation of Design Coverage and Proof Relevance}

To evaluate how effectively the generated assertions capture relevant design logic and contribute to formal verification, we adopt two complementary metrics: COI and PC. COI assesses the extent of design logic potentially influenced by the generated properties, while PC measures the coverage of logic required to prove them.

Table~\ref{tab:structural_coverage} presents the results across six benchmarks. HierAssert achieves an average COI coverage of 89.75\%, outperforming SA, AM-Pro, and AF, which achieve 56.76\%, 80.70\%, and 78.10\%, respectively. It obtains the highest COI coverage on all six benchmarks, indicating that its assertions capture a broader range of relevant design logic. For PC, HierAssert achieves an average coverage of 84.01\%, compared with 68.35\% for AM-Pro, 60.50\% for AF, and 29.79\% for SA. Excluding SHA3, where AM-pro obtains the highest coverage, HierAssert achieves the highest PC on the remaining five designs, with a substantial advantage in average PC coverage over all competing methods.

Overall, the improvements in COI and PC suggest that HierAssert captures the design logic more comprehensively rather than merely generating more assertions. By progressively decomposing architectural requirements into specific behavioral conditions, HierAssert makes implicit functional constraints explicit and maps them to relevant RTL signals and temporal relationships. More importantly, contract composition helps ensure that these fine-grained constraints collectively preserve the original architectural intent, preventing important behavioral requirements from being overlooked during decomposition. This combination enables the generated assertions to establish more complete constraints over the relevant design logic, resulting in higher COI and PC coverage.

\subsection{Evaluation of Mutation-Based Error Detection}

Mutation-based error detection represents the ultimate objective of assertion generation. Unlike syntax validity and formal provability, it requires assertions to impose sufficiently restrictive constraints to distinguish faulty designs from correct behavior. Consequently, achieving high error detection rates remains a major challenge for existing assertion generation methods \cite{b13}. Therefore, we employ JasperGold's built-in mutation testing to systematically evaluate the error detection capability of generated assertions.

\begin{figure}[t]
    \centering
    \includegraphics[width=1\columnwidth]{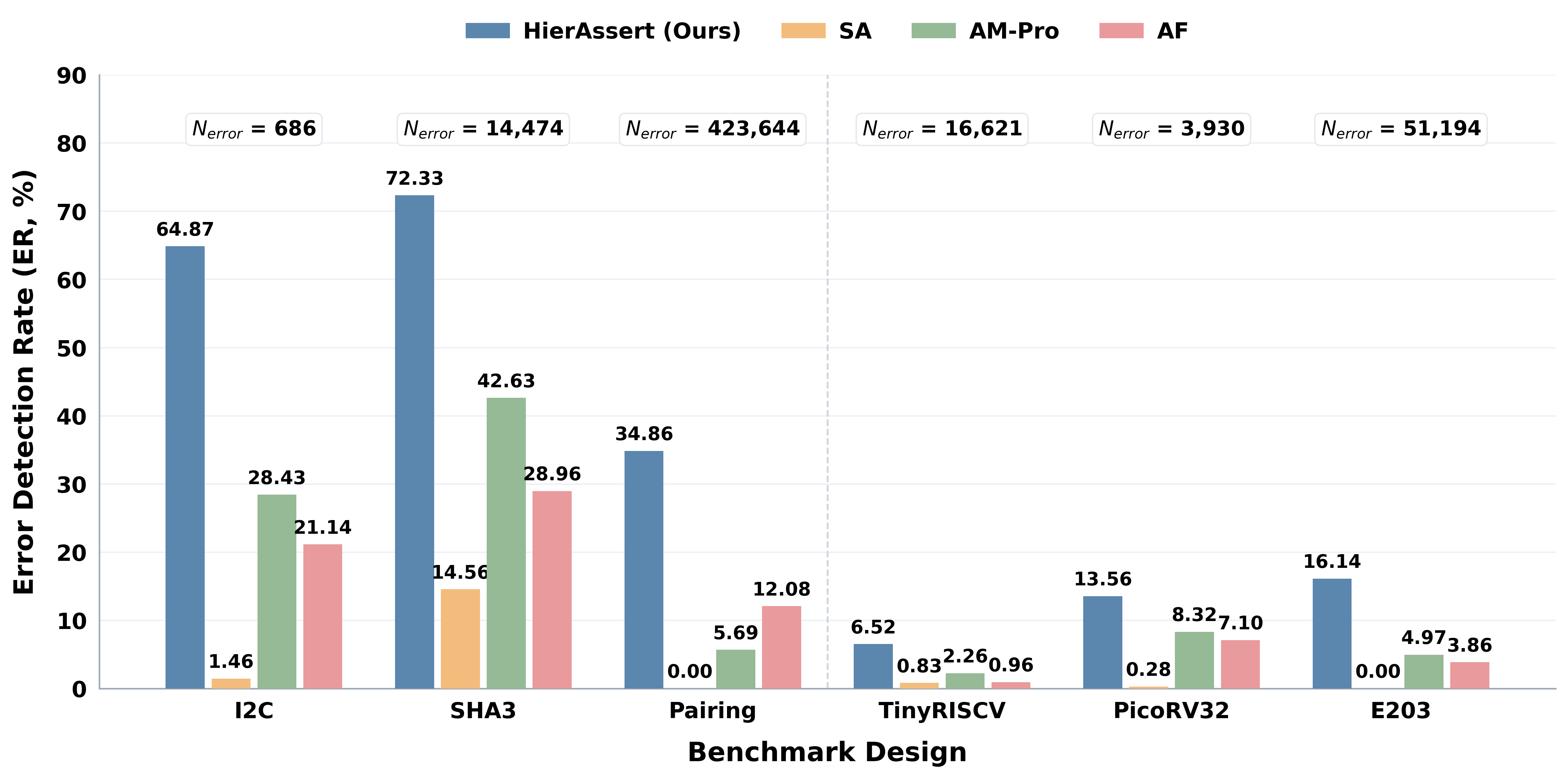}
    \caption{Mutation testing results across six benchmarks.}
    \label{fig:mutation}
\end{figure}

Fig.~\ref{fig:mutation} illustrates the number of injected mutants for each benchmark ($N_{error}$) and the corresponding error detection rates achieved by the evaluated methods. HierAssert achieves an average error detection rate of 34.71\%, substantially outperforming AM-Pro (15.38\%), AF (12.35\%), and SA (2.86\%). Notably, HierAssert achieves the highest detection rate on all six benchmark designs, demonstrating consistent improvements across both block-level and CPU-level designs.

The improvements are particularly evident on the block-level benchmarks. For I2C and SHA3, HierAssert achieves error detection rates of 64.87\% and 72.33\%, respectively, substantially exceeding those of all baselines. On Pairing, it also reaches 34.86\%, compared with 12.08\% for the second-best method. Although the detection rates are relatively lower on CPU-level designs, HierAssert significantly outperforms all competing methods on TinyRISCV, PicoRV32, and E203 in terms of error detection rate.

These results highlight the distinction between generating formally valid assertions and producing assertions with strong fault-detection capabilities. An assertion may be syntactically correct and successfully proven against the original design, yet still fail to distinguish faulty implementations from the intended behavior. Moreover, the relatively low proven rates of existing methods suggest that \textbf{even when LLMs correctly extract verification intentions, they may struggle to translate them into sufficiently complex and formally valid constraints}. This can lead to incorrect or incomplete assertions, further limiting their error-detection effectiveness.

\subsection{Ablation Study}

\begin{table}[t]
\centering
\scriptsize
\caption{Ablation study on hierarchical constraint construction.}
\label{tab:ablation_hierarchy}
\setlength{\tabcolsep}{7pt}
\renewcommand{\arraystretch}{1.2}

\resizebox{0.90\columnwidth}{!}{
\begin{tabular}{lccc}
\toprule
\textbf{Metric} &
\textbf{HierAssert} &
\textbf{w/o Hierarchy} &
\textbf{Change (pp)} \\
\midrule

$SR$ (\%)
& \best{99.99}
& 96.98
& -3.01  \\

$PR$ (\%)
& \best{94.46}
& 87.86
& -6.60  \\

$COI$ (\%)
& \best{89.75}
& 86.50
& -3.25  \\

$PC$ (\%)
& \best{84.01}
& 75.20
& -8.81  \\

$ER$ (\%)
& \best{34.71}
& 18.22
& -16.49  \\

\bottomrule
\end{tabular}
}
\end{table}

\subsubsection{\textbf{Effectiveness of Hierarchical Constraint Construction}}

Table~\ref{tab:ablation_hierarchy} presents the ablation results of hierarchical constraint construction. Specifically, we retain the hierarchical decomposition objective but replace our carefully designed decomposition framework with a simple prompting strategy that directly instructs the LLM to perform the hierarchical decomposition on its own. This allows us to examine whether explicitly structuring and guiding the decomposition process provides benefits beyond merely prompting the LLM to generate hierarchical constraints. All other components remain unchanged to isolate the contribution of the proposed framework.

The results show that replacing the proposed hierarchical decomposition framework with simple prompting leads to consistent degradation across all evaluation metrics. The SR and PR decrease by 3.01 and 6.60 percentage points, respectively, indicating that the proposed decomposition framework provides more effective guidance for the LLM to generate syntactically valid and formally verifiable assertions than simple prompting alone. Meanwhile, COI and PC decrease by 3.25 and 8.81 percentage points, respectively.

More importantly, ER exhibits the most significant degradation, dropping from 34.71\% to 18.22\%, a reduction of 16.49 percentage points. This substantial gap reveals that merely prompting the LLM to perform hierarchical decomposition does not ensure the construction of sufficiently restrictive behavioral constraints. Although the LLM can identify functional requirements and organize them into hierarchical levels, it lacks explicit guidance on how to progressively translate these requirements into precise behavioral conditions and temporal relationships. As a result, the generated assertions tend to capture the general functional intent without adequately constraining the detailed behaviors that distinguish correct implementations from faulty ones. In contrast, HierAssert provides a systematic decomposition and constraint construction process, guiding the LLM to progressively refine high-level requirements into fine-grained behavioral properties. This enables the generated assertions to impose more precise restrictions on RTL behavior, making them substantially more sensitive to subtle design defects.

\subsubsection{\textbf{Effectiveness of SAT-Based Contract Composition and Refinement}}

\begin{table}[t]
\centering
\scriptsize
\caption{Ablation study on SAT-based contract composition and refinement.}
\label{tab:ablation_sat}
\setlength{\tabcolsep}{5pt}
\renewcommand{\arraystretch}{1.2}

\resizebox{0.87\columnwidth}{!}{
\begin{tabular}{lccc}
\toprule
\textbf{Metric} &
\textbf{HierAssert} &
\textbf{w/o SAT} &
\textbf{Change (pp)} \\
\midrule

$COI$ (\%)
& \best{89.75} & 89.60 & -0.15 \\

$PC$ (\%)
& \best{84.01} & 80.20 & -3.81 \\

$ER$ (\%)
& \best{34.71} & 30.20 & -4.51 \\

\midrule
\multicolumn{4}{c}{\textbf{SAT Refinement: Additional Assertions}} \\
\midrule

\textbf{Module-Level}
& \multicolumn{3}{c}{I2C: 12 \quad SHA3: 21 \quad Pairing: 46} \\

\textbf{CPU-Level}
& \multicolumn{3}{c}{TinyRISCV: 7 \quad PicoRV32: 13 \quad E203: 106} \\

\midrule
\textbf{Total Added}
& \multicolumn{3}{c}{\best{205}} \\

\bottomrule
\end{tabular}
}
\end{table}

Table~\ref{tab:ablation_sat} presents the ablation results of SAT-based contract composition and refinement. As expected, after removing this component, PC decreases by 3.81 percentage points, indicating that without composition checking, some missing behavioral constraints remain unidentified, reducing the design logic effectively involved in formal proof. 

More importantly, ER decreases from 34.71\% to 30.20\%, demonstrating that individually valid Child VCs do not necessarily provide sufficient collective constraints for detecting design defects. Without SAT-based implication checking and counterexample-guided refinement, gaps between the generated Child VCs and their corresponding architectural requirements may remain unresolved, leaving certain faulty behaviors undetected. In contrast, HierAssert identifies these gaps through SAT-based analysis and guides the LLM to generate additional specification-supported constraints. As shown in the table, this process contributes 205 additional assertions across six benchmarks, further strengthening the completeness of the generated contracts and improving their fault detection capability.

\subsubsection{\textbf{Effectiveness of Syntax and Type Validation}}

\begin{table}[t]
\centering
\scriptsize
\caption{Ablation study on the effectiveness of assertion validation.}
\label{tab:ablation_validation}
\setlength{\tabcolsep}{7pt}
\renewcommand{\arraystretch}{1.2}

\resizebox{0.9\columnwidth}{!}{
\begin{tabular}{lccc}
\toprule
\textbf{Metric} &
\textbf{HierAssert} &
\textbf{w/o Validation} &
\textbf{Change (pp)} \\
\midrule

$SR$ (\%)
& \best{99.99}
& 98.75
& -1.24  \\

$PR$ (\%)
& \best{94.46}
& 94.21
& -0.25  \\

\bottomrule
\end{tabular}
}
\end{table}

Table~\ref{tab:ablation_validation} presents the ablation results of assertion validation. Without this component, the syntax pass rate decreases from 99.99\% to 98.75\%, while the proven rate slightly drops from 94.46\% to 94.21\%. These results indicate that static validation helps eliminate syntactically invalid candidates and marginally improves formal verification quality. More importantly, the relatively small performance degradation across both metrics demonstrates that HierAssert's hierarchical constraint construction already provides a strong foundation for generating syntactically valid and formally verifiable assertions, while the validation stage further improves their reliability by filtering potentially problematic candidates.

\subsection{Discussion on the Risk of Inheriting Latent Errors in the RTL}

Despite its specification-grounded design, HierAssert cannot completely eliminate the risk of inheriting latent errors from the RTL under verification. This limitation arises from the inherent gap between specifications and implementations, and remains a common challenge for existing RTL-aware assertion generation approaches. 

This challenge also exists in practical industrial verification scenarios. Verification engineers do not always have direct access to the original RTL designers or complete knowledge of the intended implementation decisions. Even when the specification serves as the authoritative reference for functional correctness, engineers still need to examine the RTL to understand signal mappings, module boundaries, and temporal dependencies. Therefore, completely avoiding implementation information during assertion construction is neither realistic nor necessarily desirable.

To mitigate this risk, HierAssert explicitly separates the roles of SPEC and RTL throughout constraint construction. The SPEC remains the authoritative source for determining triggering conditions, expected outcomes, and functional requirements, while RTL is primarily used to identify observable signals, module scopes, and relevant temporal relationships. Moreover, HierAssert prioritizes module input/output ports and sequential registers, which expose externally observable behaviors and meaningful state transitions, while avoiding unnecessary dependence on internal temporary variables. This prioritization reflects a practical assumption in industrial verification that module interfaces generally serve as stable functional contracts, whereas latent design defects are more likely to arise from subtle internal control and datapath implementation details, rather than fundamental errors in module-level interface definitions \cite{b12}. Furthermore, each generated VC retains its corresponding specification evidence, ensuring that its expected behavior can be traced back to an explicit functional requirement rather than being justified solely by the existing RTL implementation.

Although these measures cannot guarantee complete independence from latent RTL defects, they provide a systematic way to limit implementation-induced error inheritance while retaining the implementation awareness necessary for practical assertion generation.

\subsection{Further Experiment: Impact of Specification Completeness on Error Detection}

An important observation from our experiments is that error detection capability is strongly influenced by specification completeness and clarity. When implementation behaviors are omitted or ambiguously specified, generating sufficiently restrictive assertions becomes difficult. This limitation is particularly evident in CPU-level benchmarks. Unlike module-level designs with more focused functional descriptions, TinyRISCV and PicoRV32 have specifications offering limited guidance on internal implementation behaviors. Although E203 provides more extensive architectural and instruction-set descriptions, its specification remains insufficient for a processor of its complexity and scale. Consequently, many fine-grained control and datapath behaviors remain unspecified, limiting the ability of specification-grounded assertions to constrain these behaviors and detect related defects. Improving assertion generation alone cannot fully overcome this limitation; richer and more precise specifications are also essential for achieving higher error detection coverage. 

\begin{figure}[t]
    \centering
    \includegraphics[width=0.99\columnwidth]{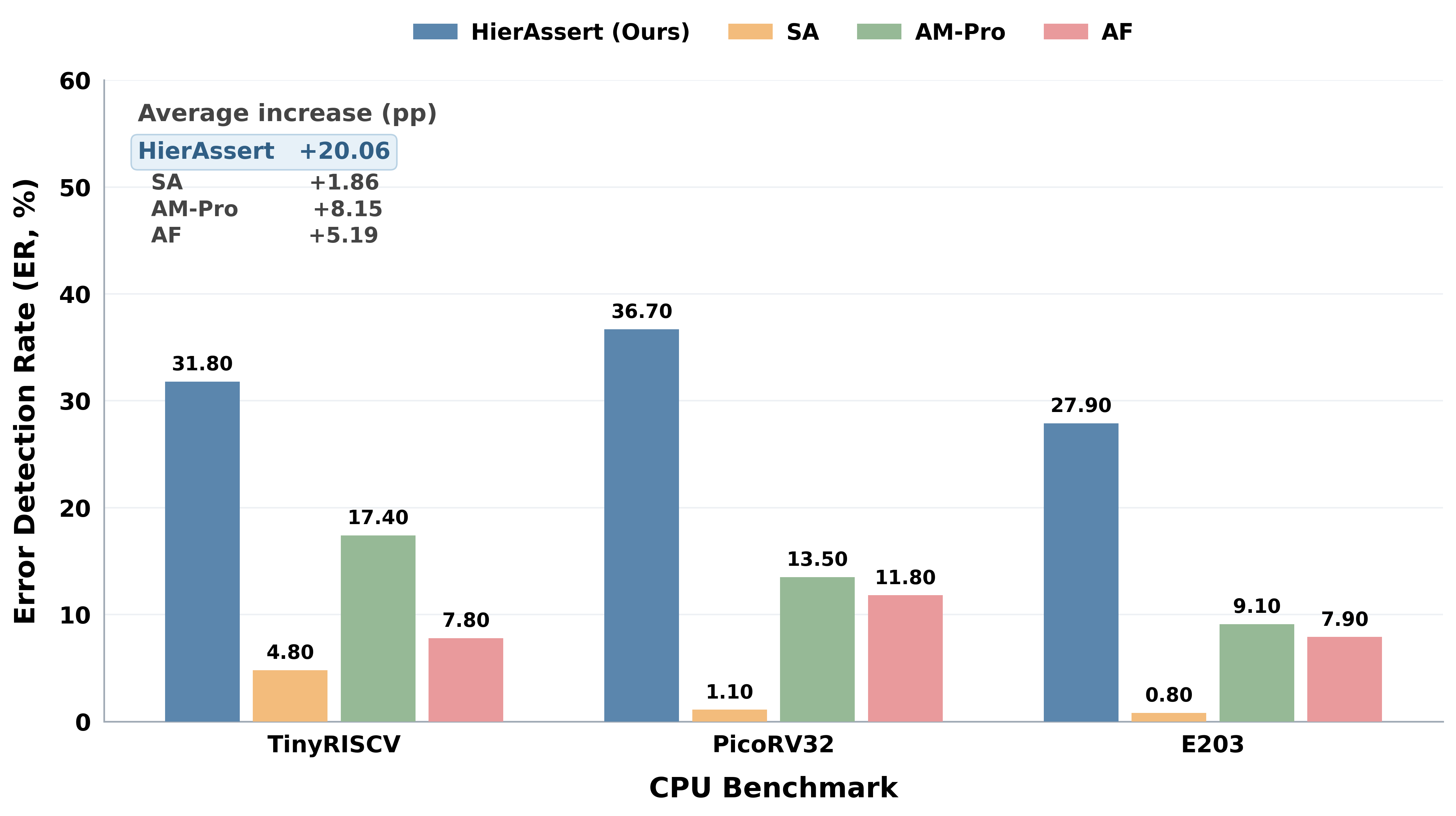}
    \caption{Impact of SPEC augmentation on error detection}
    \label{fig:mutation_spec}
\end{figure}

To further investigate the impact of specification completeness on error detection, we conduct an additional study using LLM-assisted functional specification augmentation. Specifically, an LLM analyzes the Golden RTL to identify functional behaviors already mentioned but insufficiently described in the original specifications, and enriches the corresponding descriptions in the original SPEC. Importantly, this augmentation focuses on clarifying existing functional requirements, such as control behaviors, interface interactions, and data-processing requirements, rather than introducing new requirements or exhaustively enumerating low-level RTL implementation details. We then provide the augmented specifications to all four assertion generation methods and repeat mutation testing on three CPU-level benchmarks under the same experimental settings. Fig. ~\ref{fig:mutation_spec} illustrates the impact of functional specification augmentation on mutation-based error detection across the three CPU-level benchmarks.

The results demonstrate the potential of specification augmentation to improve mutation-based error detection,. By enriching the original specifications with high-level functional descriptions extracted from Golden RTL, HierAssert achieves substantial EDR improvements of 25.28, 23.14, and 11.76 percentage points on TinyRISCV, PicoRV32, and E203, respectively, yielding an average increase of 20.06 percentage points. Although all methods benefit from the augmented specifications, HierAssert exhibits the largest average improvement, suggesting its stronger ability to translate enriched functional descriptions into effective constraints. These findings highlight the potential of HierAssert to further improve error detection when provided with more complete functional specifications.

\section{Conclusion}

In this paper, we present HierAssert, a hierarchical constraint construction framework for LLM-assisted RTL assertion generation. Through specification-grounded decomposition, implementation-aware constraint construction, and SAT-based contract composition and refinement, HierAssert progressively transforms high-level architectural requirements into fine-grained behavioral constraints. This process guides the LLM in identifying functional responsibilities, constructing precise temporal properties, and refining the completeness of generated assertions. Experiments on six module-level and CPU-level RTL benchmarks achieve an average syntax pass rate of 99.99\%, proven rate of 94.46\%, COI coverage of 89.75\%, proof-core coverage of 84.01\%, and mutation-based error detection rate of 34.71\%, consistently outperforming the evaluated baselines. Furthermore, ablation studies demonstrate the importance of structured hierarchical decomposition and SAT-based refinement, particularly in improving the fault detection capability of generated assertions. These results demonstrate the effectiveness of HierAssert in generating not only formally verifiable but also sufficiently restrictive assertions for detecting subtle RTL design defects.


\bibliographystyle{plain}
\bibliography{reference}

@inproceedings{b1,
  author    = {Foster, Harry},
  title     = {Assertion-Based Verification: Industry Myths to Realities (Invited Tutorial)},
  booktitle = {Computer Aided Verification},
  series    = {Lecture Notes in Computer Science},
  volume    = {5123},
  pages     = {5--10},
  year      = {2008},
  publisher = {Springer},
  doi       = {10.1007/978-3-540-70545-1_3}
}

@inproceedings{b3,
  author    = {Hekmatpour, Amir and Salehi, Azadeh},
  title     = {Block-based Schema-driven Assertion Generation for Functional Verification},
  booktitle = {Proceedings of the 14th Asian Test Symposium (ATS)},
  pages     = {34--39},
  year      = {2005},
  publisher = {IEEE},
  doi       = {10.1109/ATS.2005.30}
}

@article{b4,
  author  = {Germiniani, Samuele and Pravadelli, Graziano},
  title   = {{HARM}: A Hint-Based Assertion Miner},
  journal = {IEEE Transactions on Computer-Aided Design of Integrated Circuits and Systems},
  volume  = {41},
  number  = {11},
  pages   = {4277--4288},
  year    = {2022},
  doi     = {10.1109/TCAD.2022.3197525}
}

@inproceedings{b5,
  author    = {Vasudevan, Shobha and Sheridan, David and Patel, Sanjay and Tcheng, David and Tuohy, Bill and Johnson, Daniel},
  title     = {{GoldMine}: Automatic Assertion Generation Using Data Mining and Static Analysis},
  booktitle = {2010 Design, Automation \& Test in Europe Conference \& Exhibition (DATE)},
  pages     = {626--629},
  year      = {2010},
  publisher = {IEEE},
  doi       = {10.1109/DATE.2010.5457129}
}

@article{b7,
  author  = {Kande, Rahul and Pearce, Hammond and Tan, Benjamin and Dolan-Gavitt, Brendan and Thakur, Shailja and Karri, Ramesh and Rajendran, Jeyavijayan},
  title   = {(Security) Assertions by Large Language Models},
  journal = {IEEE Transactions on Information Forensics and Security},
  volume  = {19},
  pages   = {4374--4389},
  year    = {2024},
  doi     = {10.1109/TIFS.2024.3372809}
}

@inproceedings{b6,
  author    = {Yan, Zhiyuan and Fang, Wenji and Li, Mengming and Li, Min and Liu, Shang and Xie, Zhiyao and Zhang, Hongce},
  title     = {{AssertLLM}: Generating Hardware Verification Assertions from Design Specifications via {Multi-LLMs}},
  booktitle = {Proceedings of the 30th Asia and South Pacific Design Automation Conference},
  pages     = {614--621},
  year      = {2025},
  publisher = {ACM},
  doi       = {10.1145/3658617.3697756}
}

@inproceedings{b8,
  author    = {Lyu, Hongqin and Wang, Yonghao and Du, Yunlin and Shi, Mingyu and Chao, Zhiteng and Li, Wenxing and Wang, Tiancheng and Li, Huawei},
  title     = {{AssertGen}: Enhancement of {LLM}-aided Assertion Generation through Cross-Layer Signal Bridging},
  booktitle = {2025 IEEE 34th Asian Test Symposium (ATS)},
  pages     = {25--30},
  year      = {2025},
  publisher = {IEEE},
  doi       = {10.1109/ATS66998.2025.00013}
}

@article{b9,
  title={From Indiscriminate to Targeted: Efficient RTL Verification via Functionally Key Signal-Driven LLM Assertion Generation},
  author={Wang, Yonghao and Lyu, Hongqin and Chen, Boling and Bao, MinYang and Ding, Wenchao and Gu, Feng and Chao, Zhiteng and Mu, Jianan and Shi, Kan and Wang, Tiancheng and others},
  journal={arXiv preprint arXiv:2604.08932},
  year={2026}
}

@INPROCEEDINGS{b10,
  author={Wang, Yonghao and Yin, Yang and Lyu, Hongqin and Zhou, Jiaxin and Chao, Zhiteng and Shi, Mingyu and Ding, Wenchao and Du, Yunlin and Ye, Jing and Wang, Tiancheng and Li, Huawei},
  booktitle={2026 Design, Automation \& Test in Europe Conference (DATE)}, 
  title={CoverAssert: Iterative LLM Assertion Generation Driven by Functional Coverage via Syntax-Semantic Representations}, 
  year={2026},
  volume={},
  number={},
  pages={1-3},
  doi={10.23919/DATE69613.2026.11539151}}

@article{b11,
  title={Deepassert: An llm-aided verification framework with fine-grained assertion generation for modules with extracted module specifications},
  author={Wang, Yonghao and Zhou, Jiaxin and Lyu, Hongqin and Chao, Zhiteng and Wang, Tiancheng and Li, Huawei},
  journal={arXiv preprint arXiv:2509.14668},
  year={2025}
}

@inproceedings{b12,
  title={Assertminer: Module-level spec generation and assertion mining using static analysis guided llms},
  author={Lyu, Hongqin and Wang, Yonghao and Zhou, Jiaxin and Chao, Zhiteng and Wang, Tiancheng and Li, Huawei},
  booktitle={2026 31st Asia and South Pacific Design Automation Conference (ASP-DAC)},
  pages={432--438},
  year={2026},
  organization={IEEE}
}

@article{b13,
  title={AssertLLM2: A Comprehensive LLM Benchmark for Assertion Generation from Design Specifications},
  author={Wu, Yuchao and Fang, Wenji and Wang, Jing and Li, Wenkai and Guo, Ziyan and Xie, Zhiyao},
  journal={arXiv preprint arXiv:2605.27472},
  year={2026}
}

@inproceedings{b15,
  title={Assertionforge: Enhancing formal verification assertion generation with structured representation of specifications and rtl},
  author={Bai, Yunsheng and Hamad, Ghaith Bany and Suhaib, Syed and Ren, Haoxing},
  booktitle={2025 IEEE International Conference on LLM-Aided Design (ICLAD)},
  pages={85--92},
  year={2025},
  organization={IEEE}
}

@inproceedings{b16,
  title={Stellar: Structure-guided llm assertion retrieval and generation for formal verification},
  author={Rajabi, Saeid and Yang, Chengmo and Patnaik, Satwik},
  booktitle={Proceedings of the 63rd ACM/IEEE Design Automation Conference},
  pages={1--7},
  year={2026}
}

@article{b17,
  title={Spec2assertion: Automatic pre-rtl assertion generation using large language models with progressive regularization},
  author={Wu, Fenghua and Pan, Evan and Kande, Rahul and Quinn, Michael and Tyagi, Aakash and Houngninou, David Kebo and Rajendran, Jeyavijayan and Hu, Jiang},
  journal={arXiv preprint arXiv:2505.07995},
  year={2025}
}

@article{b18,
  title={Assertcoder: Llm-based assertion generation via multimodal specification extraction},
  author={Tian, Enyuan and Ci, Yiwei and Yang, Qiusong and Li, Yufeng and Lyu, Zhichao},
  journal={arXiv preprint arXiv:2507.10338},
  year={2025}
}

@article{b19,
  title={AssertMiner-pro: Enhanced module-level spec generation and assertion mining with LLM guided by top-down hierarchical strategies},
  author={Wang, Yonghao and Zhou, Jiaxin and Lyu, Hongqin and Chen, Boling and Shi, Mingyu and Chao, Zhiteng and Wang, Tiancheng and Li, Huawei},
  journal={Integration},
  pages={102797},
  year={2026},
  publisher={Elsevier}
}

@inproceedings{b20,
  author    = {Gupta, Adarsh and Mali, Bhabesh and Karfa, Chandan},
  title     = {{SANGAM}: {SystemVerilog} Assertion Generation
               via Monte Carlo Tree Self-Refine},
  booktitle = {2025 IEEE International Conference on LLM-Aided Design (ICLAD)},
  pages     = {180--187},
  year      = {2025},
  publisher = {IEEE},
  doi       = {10.1109/ICLAD65226.2025.00024}
}

@misc{b21,
  author       = {{YosysHQ}},
  title        = {{PicoRV32}: A Size-Optimized {RISC-V CPU}},
  howpublished = {\url{https://github.com/YosysHQ/picorv32}},
  note         = {GitHub repository. Accessed: 2026-11-06}
}

@misc{b22,
  author       = {{liangkangnan}},
  title        = {{tinyriscv}: A Very Simple and Easy to Understand {RISC-V} Core},
  howpublished = {\url{https://github.com/liangkangnan/tinyriscv}},
  note         = {GitHub repository. Accessed: 2026-11-06}
}

@misc{b23,
  author       = {{SI-RISCV}},
  title        = {Hummingbird {E203} Open-Source Processor Core},
  howpublished = {\url{https://github.com/SI-RISCV/e200_opensource}},
  note         = {GitHub repository. Accessed: 2026-11-06}
}

@misc{b24,
  author       = {{Cadence Design Systems}},
  title        = {{JasperGold} Formal Verification Platform},
  howpublished = {\url{https://www.cadence.com/en_US/home/tools/system-design-and-verification/formal-and-static-verification.html}},
  note         = {Version 21.12.002. Accessed: 2026-11-06}
}

\end{document}